\documentclass[aps,prd,reprint,superscriptaddress,nofootinbib]{revtex4-1}
\usepackage{cuted} 
\usepackage[normalem]{ulem}
\usepackage[normalem]{ulem}
\usepackage{xcolor}
\usepackage{mdframed}
\usepackage[T1]{fontenc} 

\usepackage{graphicx,epsfig}
\usepackage{bbm}
\usepackage{graphics,dcolumn,bm, float}
\usepackage{amssymb,amsmath,rotate,color,amsfonts}
\usepackage[title,titletoc,toc]{appendix}
\usepackage{mathtools}
\usepackage{booktabs}
\usepackage{tcolorbox}
\usepackage{tikz-cd}
\usetikzlibrary{shadings}
\usepackage{xcolor}
\usepackage{tikz-3dplot}
\usepackage{setspace}
\usepackage{graphicx}
\usepackage{wrapfig}
\usepackage{lipsum}
\usepackage{mwe}
\usepackage[mathlines]{lineno}
\usepackage[mathscr]{euscript}
\usepackage{bbold}
\usepackage{pgfplots}
\usepackage{float}
\usepackage{tkz-euclide}
\usepackage{braket}
\usepackage{physics}
\usepackage[caption=false]{subfig}
\usepackage[export]{adjustbox}
\usepackage{tikz}
\usepackage{slashed}
\usepackage{bm}
\usepackage{multirow}
\usetikzlibrary{through,calc}
\usetikzlibrary{positioning}

\usepackage{hyperref}

\makeatletter
\def\pre@bibdata{revtex-notes}
\makeatother

\newcommand{\be}{\begin{equation}}
	\newcommand{\ee}{\end{equation}}
\newcommand{\bea}{\begin{eqnarray}}
	\newcommand{\eea}{\end{eqnarray}}
\newcommand{\nn}{\nonumber}

\tdplotsetmaincoords{70}{120} 

\begin{document}

\nocite{*}

\title{Evolving dark dimension and the refined trans-Planckian censorship conjecture}

\preprint{}

\author{Armin Ghazi}
\email{armin.gh.kh@gmail.com}
\author{Ahmad Moradpouri}
\email{Ahmadreza.Moradpour@gmail.com}
\affiliation{Research Center for High Energy Physics, Department of Physics, Sharif University of Technology, P.O.Box 11155-9161, Tehran, Iran.}
\begin{abstract}
	String theory is widely believed to be incompatible with a stable de Sitter vacuum, and the de Sitter conjecture and trans-Planckian Censorship Conjecture (TCC) attempt to quantify this subtlety. The dark dimension scenario, in turn, relates the smallness of the cosmological constant to the existence of an additional mesoscopic dimension. In this paper, we employ a refined version of the TCC, which is consistent only with an evolving dark dimension. We first present supporting evidence for the refined TCC from string theory and M-theory. We then investigate its cosmological implications and derive a lower bound on the dark matter density arising from Kaluza-–Klein modes in the evolving dark dimension. Furthermore, we obtain highly restrictive constraints on the energy scale of inflation, finding that the inflationary energy scale must lie around $V^{\frac{1}{4}}\sim(10^{-16}-10^{-17})M_p$.
\end{abstract}

	\maketitle
	\flushbottom
	
	
	
	
	\section{Introduction}
Identifying the fundamental principles of quantum gravity is one of the main goals of current theoretical physics investigations. The swampland program~\cite{palti2019swampland,VANBEEST20221,agmon2022lectures}, which originated from string theory, is an active area of research in recent years and it aims to identify universal principles that determine whether an effective field theory can be consistently coupled to gravity. The conjectures proposed within this program cover a wide range of topics, from early-universe cosmology to particle physics models~\cite{obied2018sitterspaceswampland,Ooguri_2019,bedroya2020trans,Montero_2023,Gendler:2024gdo,Obied:2023clp,Law-Smith:2023czn,Gonzalo:2022jac,Bedroya:2019tba,Gonzalo:2021zsp,Vafa:2024fpx}.

Some of these conjecture such as de-Sitter conjecture and trans-Planckian Censorship Conjecture (TCC)~\cite{obied2018sitterspaceswampland,bedroya2020trans} are against very well motivated ideas such as inflation in the early universe.  Inflationary models~\cite{PhysRevD.23.347,LINDE1983177,STAROBINSKY198099} successfully address several cosmological puzzles, including the horizon and flatness problems. However, they are often confronted with a problem known as the trans-Planckian problem~\cite{Martin_2001}. Among the conjectures of the swampland program, the trans-Planckian censorship conjecture (TCC)~\cite{bedroya2020trans} seeks to address this issue by postulating that, in a consistent theory of quantum gravity, trans-Planckian quantum fluctuations must never become classical by crossing the Hubble horizon. More specifically, in an expanding universe with scale factor $a(t)$, the TCC imposes the following bound between an initial time $t_i$ and a final time $t_f$:
\bea
\label{TCC bound}
\frac{a(t_f)}{a(t_i)}<\frac{M_p}{H_f},
\eea
where $M_p$ is the Planck mass and $H_f$ is the Hubble parameter at the final time $t_f$. The TCC places stringent constraints on inflationary models and imposes an upper bound on the duration of inflation. In particular, for a de Sitter spacetime with a constant Hubble parameter $H$, it yields the following upper bound on the lifetime~~\cite{bedroya2020trans}:
\bea
\tau<\frac{1}{H}\log\frac{M_p}{H}.
\eea
The TCC also constrains the Hubble parameter during inflation. For example, assuming instantaneous reheating, one can estimate the Hubble scale as~\cite{Bedroyainflationary}
\bea
H\sim V^{\frac{1}{2}}\sim 10^{-20}M_p,
\eea
where $V$ denotes the inflationary potential energy density. 

In the standard TCC bound~\eqref{TCC bound}, the fundamental scale is the Planck scale. However, as shown in~\cite{Dvaliblackholes,Dvali_2010,dvalispecies}, in the presence of a large number of light species, the Planck mass does not necessarily represent the energy scale at which gravity becomes strongly coupled and perturbation theory breaks down. Instead, this scale is lowered to the so-called species scale, $\Lambda_s$, given by
\bea
\label{speciesscale}
\Lambda_s=\frac{M_p}{(2\pi N)^{\frac{1}{d-2}}},
\eea
where $d$ is the spacetime dimension and $N$ denotes the number of light species. Therefore, in the TCC bound~\eqref{TCC bound} we expect to replace the Planck scale $M_p$ with the species scale. Furthermore, string theory, due to distance conjecture~\cite{Ooguri_2007}, predicts a tower of light modes in the asymptotic of the moduli space. And the emergent string conjecture~\cite{lee2022}, characterizes the nature of the tower of light particles which are connected to the species scale. In the infinite distance of the moduli space of the theory, either we have a decompactified phase or a weakly coupled string theory. Then the species scale corresponds to the higher-dimensional Planck mass or the string mass scale.  

Several refined versions of the TCC have been studied~\cite{Cai_2020,anchordoqui2026}, in which the Planck mass is replaced by the species scale. A sharpened refinement of the TCC~\cite{moradpouri2026} argues that, in dynamical situations where the species scale also evolves with time, the conjecture then requires that the effective species length that evolves during the interval $[t_i,t_f]$ must remain smaller than the species length at the final time $t_f$. More concretely,
\bea
\label{refinedTCCbound}
\frac{a_f}{a_i}\frac{1}{\Lambda_s(t_i)}\leq\frac{1}{\Lambda_s(t_f)},
\eea
The above bound implies that when we have a nontrivial profile for the species scale, it must evolve with time in an expanding universe, in contrast to the standard TCC bound~\eqref{TCC bound}, in which the Planck mass is replaced by the species scale. The latter allows the species scale to remain constant over a finite period.

The refined TCC bound~\eqref{refinedTCCbound} is somewhat unusual, as it implies that moduli fields associated with the species scale should not be stabilized. In this respect, it bears some similarity to the de Sitter conjecture, which excludes positive local minima of scalar potentials arising in string theory. The refined TCC bound may also lose its relevance in the absence of a nontrivial moduli space. For example, in decompactified M-theory, the species scale is simply the eleven-dimensional Planck mass, which is constant, and hence the refined TCC bound has no natural meaning. This limitation should not be regarded as a criticism, since many swampland conjectures, including the de Sitter conjecture, may likewise have no applicability in decompactified M-theory. Nevertheless, as we demonstrate in Section~\ref{evidenceforrefinedTCC}, the refined TCC bound is satisfied in several nontrivial settings.

The dark dimension scenario~\cite{Montero_2023}, motivated by the generalized distance conjecture~\cite{Lust_2019}, the emergent string conjecture, and observational evidence for the smallness of the cosmological constant, proposes that our universe contains an additional mesoscopic dimension with a characteristic size of $R\sim \Lambda^{-\frac{1}{4}}$. This scenario establishes connections between several seemingly unrelated phenomena, including the observed value of the cosmological constant, the nature of dark matter, and neutrino and axion physics~\cite{gonzalo2022darkd,vafa2024swampland,gendler2024axionsdarkdimension,monteroneutrino,anchordoquicosmology}. The existence of a large extra dimension with a characteristic size of $R\sim\mu m$ also provides a promising target for current and future experimental investigations. In particular, experiments have tested Newton's law of gravitation down to distances of approximately $30\mu m$~\cite{Lee:2020zjt}. There are a couple of open questions concerning the dark dimension scenario: Is the extra dimension stabilized, or can its radius evolve dynamically? Most of the existing literature assumes a stabilized radius of around $R\sim\mu m$. However, DESI data~\cite{tr6y-kpc6,w4c6-1r5j} indicate, or at least allow for the interpretation of, evolving dark energy. Such evolving dark dimension has been studied through the swampland conjectures\cite{bedroya2026evolvingdarksectordark}.  Since the size of the extra dimension is related to the dark energy scale, this raises the possibility of an evolving dark dimension, which would, in turn, lead to a time-dependent species scale. Such an evolving dark energy component is also motivated by the de Sitter conjecture, which shares a conceptual similarity with the refined TCC: both disfavor the stabilization of the extra-dimensional radius under the relevant assumptions.

In this paper, we investigate the evolving dark dimension scenario in the view of the refined TCC bound~\eqref{refinedTCCbound}. The organization of this paper is as follows: In Section~\ref{dimensionalreduction}, We first compute the species scale in presence of the large extra dimension. In section~\ref{evidenceforrefinedTCC}, we give some supporting evidence for the refined TCC bound~\eqref{refinedTCCbound} in string theory and compactification of M-theory on a circle. In Section~\ref{normalcytemperature} using the concept of normalcy temperature, we provide an lower bound on the density of dark matter in the evolving dark dimension scenario. Finally, in Section~\ref{inflationbound} using the normalcy temperature and the refined TCC we provide an upper bound the energy scale of inflation which is around
\bea
V^{\frac{1}{4}}\sim (10^{-16}-10^{-17})M_{p,4},
\eea
which is against most of the inflationary models.
\section{Species scale in Einstein frame}
\label{dimensionalreduction}
Since the species scale enters the refined TCC bound~\eqref{refinedTCCbound}, we must identify how it is determined when the higher-dimensional theory is compactified on a compact manifold. Therefore, we consider a $D$-dimensional theory compactified on an $n$-dimensional compact manifold, with the metric given by
\bea
ds^2=g_{\mu\nu}dx^{\mu}dx^{\nu}+e^{2\rho(x)}\gamma_{ab}dy^ady^b\equiv g_d+e^{2\rho}g_n,
\eea
where $\mu,\nu=0,1,\ldots,d$ label the non-compact dimensions, while $a,b=1,\ldots,n$ label the compact dimensions and total spacetime dimension is $D=d+n$. The Einstein--Hilbert action in $D$ dimensions is given by
\bea
S=\frac{1}{16\pi G_D}\int d^DX\sqrt{-G}R_{D},
\eea
where $X^{M}\equiv(x^{\mu},y^n)$ denotes the higher-dimensional coordinates. The $D$-dimensional Ricci scalar can be decomposed in terms of the Ricci scalars $R_d$ and $R_n$, associated with the non-compact and compact manifolds, respectively, and the scalar field $\rho$, as follows:
\bea
R_D=R_d+e^{-2\rho}R_n-2n\frac{\Box e^{\rho}}{e^{\rho}}-n(n-1)\frac{(\partial e^{\rho})^2}{e^{2\rho}}.
\eea

To express the dimensionally reduced action in the Einstein frame, we perform a Weyl transformation of the lower-dimensional metric:
\bea
\tilde g_{\mu\nu}=e^{\frac{2n\rho}{d-2}}g_{\mu\nu}.
\eea
We also introduce a canonically normalized scalar field $\hat\rho$, defined by
\bea
\hat\rho=\sqrt{\frac{(D-d)(D-2)}{d-2}}\frac{\rho}{\kappa_d},
\eea
where $\kappa_d^2=8\pi G_d$, and $G_d=G_D/V_n$. Here, $V_n$ denotes the volume of the compact manifold, defined in terms of the metric $\gamma_{ab}$ as
\bea
V_n=\int d^ny\sqrt{\gamma}.
\eea
The resulting action is given by
\bea
\label{4daction}
&&S=\int d^dx\sqrt{\tilde g}\Big(
\frac{\tilde R}{2\kappa_d^2}
-\frac{1}{2}(\partial\hat\rho)^2-V_0e^{-2\kappa_d\sqrt{\frac{D-2}{(D-d)(d-2)}}\hat\rho}
\Big),\nn\\
\eea
where $V_0=-\frac{\int d^ny\sqrt{\gamma} R_n}{2\kappa_d^2}$. The corresponding $D$-dimensional spacetime metric can be written as
\bea
\label{higherlineelement}
ds^2=e^{-\alpha\kappa_d\hat\rho}\tilde g_{\mu\nu}dx^{\mu}dx^{\nu}+e^{\beta\kappa_d\hat\rho}\gamma_{ab}dy^ady^b,
\eea
where
\[
\alpha=2\sqrt{\frac{D-d}{(d-2)(D-2)}},
\qquad
\beta=2\sqrt{\frac{d-2}{(D-d)(D-2)}}.
\]
The dark dimension scenario corresponds to a five-dimensional spacetime ($D=5$) compactified on a circle ($n=1$). In the remainder of this paper, we adopt the notation of~\cite{anchordoqui2026} for four-dimensional Friedmann-–Robertson-–Walker (FRW) cosmology, obtained through the following identifications:
We make the following identifications:
\bea
e^{-\sqrt{\frac{2}{3}}\kappa_d\hat\rho}
=\frac{R_0}{R(t)},\qquad
y\equiv\frac{y}{R_0},
\eea
where $R_0$ is defined through $M_{p,4}^2=2\pi R_0 M_{p,5}^3$, with $M_{p,4}$ and $M_{p,5}$ denoting the four- and five-dimensional Planck masses, respectively. The line element then takes the form
\bea
ds^2=\frac{R_0}{R(t)}(-dt^2+a(t)^2d\vec x^2)+R(t)^2dy^2.
\eea

In the presence of an evolving dark dimension, the masses of Kaluza-–Klein (KK) modes vary with time, and the number of light modes can significantly affect the effective four-dimensional species scale. The KK masses in the Jordan frame are given by $m_n=n/R$. In the four-dimensional Einstein frame, however, the Weyl rescaling must also be taken into account. The corresponding KK masses are therefore
\bea
\label{einsteinmass}
m_n^E=\frac{n}{R}\sqrt{\frac{R_0}{R}}.
\eea
The number of light KK modes is determined by the condition $m_n^E\lesssim\Lambda_s$. Using this condition together with the species-scale relation~\eqref{speciesscale}, we obtain
\bea
\label{species-radious}
\Lambda_s=\frac{M_{p,4}^{\frac{2}{3}}R_0^{\frac{1}{6}}}{(2\pi)^{\frac{1}{3}}R^{\frac{1}{2}}}.
\eea
The above relation, together with Eq.~\eqref{refinedTCCbound}, allows us to estimate the radius of the dark dimension at different epochs in the cosmological history of the universe. Our primary goal is to determine the radius at the onset of radiation domination and, subsequently, to obtain an estimate of the Hubble scale during inflation.
  
\section{Evidence for the refined TCC}
\label{evidenceforrefinedTCC}
The refined TCC bound~\eqref{refinedTCCbound} was proposed in~\cite{moradpouri2026}. Since this conjecture provides the foundation for our subsequent calculations, we devote this section to presenting further supporting evidence for it. Assuming that the energy density never exceeds the Planck energy density, a violation of the standard TCC bound~\eqref{TCC bound} requires accelerated expansion or, equivalently, a violation of the strong energy condition. Such a violation is not associated with the late-time evolution of the universe, other than the epoch of dark energy domination. However, as discussed in~\cite{moradpouri2026}, the refined TCC bound~\eqref{refinedTCCbound} can, in principle, also be violated during decelerated expansion. More concretely, suppose that the refined TCC bound is violated, such that
\bea
a_f\Lambda_f\geq a_i\Lambda_i.
\eea
It is reasonable to assume that all relevant energy scales, including the Hubble parameter, remain below the species cutoff, i.e., $H<\Lambda$. Consequently, we obtain the additional constraints $\dot a_f<a_f\Lambda_f$ and $\dot a_i<a_i\Lambda_i$. Combining these inequalities with the assumed violation of the refined TCC bound, we find
\bea
&&\dot a_f<a_f\Lambda_f,\nn\\
&&\dot a_i<a_f\Lambda_f,
\eea
However, these inequalities are insufficient to establish that $\dot a_f>\dot a_i$. Therefore, it is instructive to study the cosmological solutions in string theory which are under control perturbatively and see that they are consistent with the refined TCC bound or not at late times and they are not trivially satisfied by the refined TCC. A natural first example to consider is weakly coupled string theory in ten dimensions. In the supergravity approximation, the string-frame action is given by
\bea
\label{stringaction}
S&=&  \int d^{10}x \sqrt{-g} \frac{1}{2 \kappa_{10}^2}e^{-2\phi} \Big(R + 4 (\partial_\mu \phi)^2\Big),
\eea
 by going to the Einstein frame with a proper Weyl transformation~$(g^{E}_{\mu\nu}=e^{-\frac{1}{2}\phi}g_{\mu\nu})$, the Friedmann equations take the following form in $d$ dimensions
\bea
\label{Fried1}
&&(d-1)(d-2)H^2=2\kappa_{10}^2(\frac{1}{2}\dot{\hat{\phi}}^2+V(\hat\phi)),\\
\label{Fried2}&&(d-2)\dot H=-\kappa_{10}^2 \dot{\hat{\phi}}^2,
\eea
where we have assumed the flat FRW metric, expressed as
\bea
\label{cosmologyAnsataz}
ds^2=-dt^2+a^2(t)d\vec x^2,~~~\phi=\phi(t)
\eea
and normalized $\phi$ into it's canonical form through the rescaling $\hat{\phi}=\frac{2}{\sqrt{d-2}\kappa_{10}}\phi$. In the above example, we have not potential and therefore $V=0$. The solutions of the above equations in $d=10$ dimensions are as follows
\bea
H=\frac{1}{9t},~~~\phi(t)=-\frac{4}{3}Ln(\frac{t}{t_0}),
\eea
where $t_0$ is an undetermined constant and equation of motion of the $\hat\phi$ is trivially satisfied. In the weak coupling limit, $g_s=e^{\phi}<<1$, we therefore needs $t>>t_0$. Due to the emergent string conjecture, the species scale is the string mass scale which is give by $\Lambda_s\sim\frac{1}{l_s}$, where $l_s$ is the string length scale. In terms of the dilaton field, we have 
\bea
\Lambda_s\sim e^{\frac{\phi}{4}},
\eea
and the refined TCC bound takes the following form
\bea
(\frac{t}{t_i})^{\frac{1}{9}}\leq(\frac{t}{t_i})^{\frac{1}{3}}
\eea
which is clearly true for all times $t>t_i>>t_0$ consistent with string perturbation regime.

\begin{figure}[H]
	\centering
	\includegraphics[width=0.85\columnwidth]{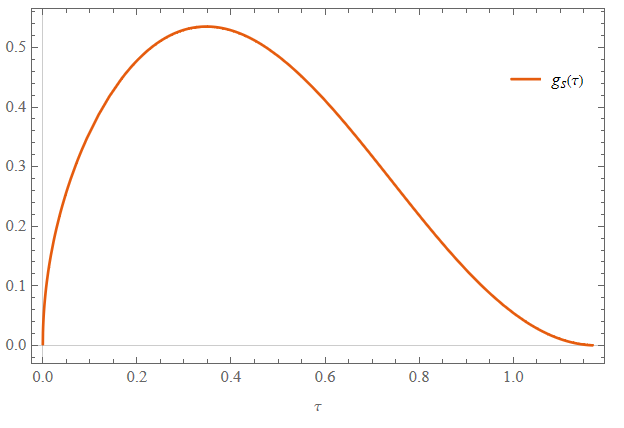}
	
	\vspace{0.3cm}
	
	\includegraphics[width=0.85\columnwidth]{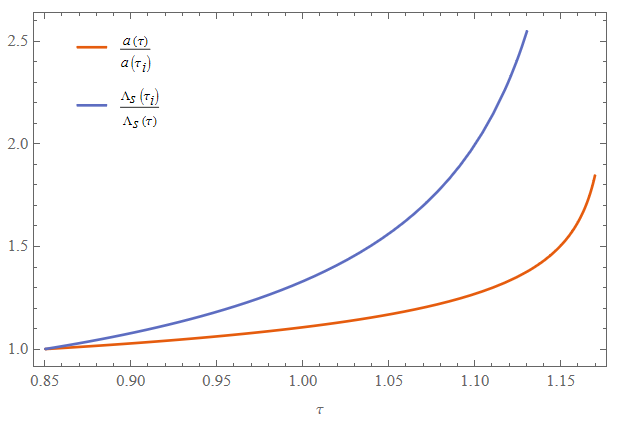}
	
	\caption{(a) The string coupling profile.
		(b) The refined TCC for initial time $\tau_i=0.85$.}
	\label{fig:string-tcc}
\end{figure}

To explore the refined TCC beyond the supergravity approximation in uncompactified string theories, we focus on O(16)$\times$O(16) string theory, which can be constructed by twisting $E_8\times E_8$ string theory~\cite{Alvarez-Gaume,Dixon:1986iz}, and is characterized by a positive vacuum energy coming from one-loop diagrams in the string frame. It is non-supersymmetric and therefore is not a superstring theory. However, due to the simplicity of its effective action, one can check the refined TCC straightforwardly. The effective action of the $O(16)\times O(16)$ string theory in the string frame takes the form
\bea
\tilde S=S-\int d^{10}x\sqrt{-g}\,\Lambda,
\eea
where $S$ is defined in Eq.~\eqref{stringaction} and $\Lambda\sim\alpha'^{-5}$. Upon transforming to the Einstein frame, the potential term in the above action gives an exponential dependence on the canonically normalized dilaton field. In ten dimensions, it takes the form
\bea
S_{\mathrm{pot}}^E=-\int d^{10}x\sqrt{-g^E}\,
\Lambda e^{\frac{5}{\sqrt{2}}\kappa_{10}\hat\phi},
\eea
where $\hat\phi$ denotes the canonically normalized dilaton field, as defined previously for ten-dimensional spacetime. The solutions of the Friedmann equations in presence of the above potential term  critically depends on the exponent of the potential term. By assuming the FRW and dilation~\eqref{cosmologyAnsataz}, in unites $\kappa_{10}^2=\frac{1}{2}$, the solutions are given by~\cite{Russo_2004}
\bea
a^9(\tau)=e^{u(\tau)+v(\tau)},~~~\phi(\tau)=\frac{4}{3}(u(\tau)-v(\tau)),
\eea
where $u(\tau)$, $v(\tau)$ and $\tau$ are defined as follows
\bea
&&u(\tau)=\frac{3}{8} log~sin(\frac{4}{3}\tau),~~~v(\tau)=-\frac{3}{2} log~cos(\frac{4}{3}\tau),\nn\\
&&\frac{d\tau}{dt}=\sqrt{\frac{9\Lambda}{32}}e^{\frac{5}{3}(u(\tau)-v(\tau))},
\eea
The range of $\tau$ is bounded by $\tau\in(0,\frac{3\pi}{8})$, corresponding to $t\in(0,\infty)$. The time dependence of the string coupling is shown in Fig.~\ref{fig:string-tcc}(a). As can be seen, the perturbative regime is valid at both early and late times. However, the curvature is large at early times, making the $\alpha'$ approximation unreliable in this regime. Therefore, the late-time regime provides a more suitable setting in which to examine the validity of the refined TCC bound~\eqref{refinedTCCbound}.
Choosing $\tau_i=0.85$, Fig.~\ref{fig:string-tcc}(b) shows that the refined TCC bound is also satisfied in this regime. In the two examples discussed above, the species scale is set by the string mass scale. We can also examine the refined TCC bound~\eqref{refinedTCCbound} in a scenario where the species scale is determined by the higher-dimensional Planck scale. A simple example is provided by M-theory compactified on a circle. The following decomposition of the eleven-dimensional metric, together with integration over the compact dimension, yields the type IIA action~\cite{becker2006string}:
\bea
ds^2=e^{-\frac{2\phi}{3}}g_{\mu\nu}dx^{\mu}dx^{\nu}+e^{\frac{4\phi}{3}}dy^2,
\eea 
where $g_{\mu\nu}$ is the metric in the string frame. By comparing this metric with the line element~\eqref{higherlineelement} for $D=11$ and $d=10$, we identify $\phi=\sqrt{2}\kappa_{10}\hat\rho$. The resulting action takes the form of Eq.~\eqref{4daction} in the Einstein frame, where $g^{E}_{\mu\nu}=e^{-\frac{1}{2}\phi}g_{\mu\nu}$ and the potential term vanishes. The Friedmann equations are then identical to Eqs.~\eqref{Fried1} and~\eqref{Fried2}, with $\hat\phi$ replaced by $\hat\rho$. Similarly, the Hubble parameter is given by $H=\frac{1}{9t}$, corresponding to $a(t)=t^{\frac{1}{9}}$. However, we choose the sign of $\hat\rho$ such that the solution describes a decompactifying universe at late times. More precisely, in units where $\kappa_{10}^2=1$, we obtain
\bea
8\dot H=-(\dot{\hat\rho})^2,
\eea
We therefore find
\bea
\hat\rho(t)=\frac{2\sqrt{2}}{3}\log\left(\frac{t}{t_0}\right).
\eea
In terms of the dilaton, $\phi=\sqrt{2}\hat\rho$, this becomes
\bea
\phi(t)=\frac{4}{3}\log\left(\frac{t}{t_0}\right).
\eea
At late times, the cosmological solution approaches a decompactifying phase in which the eleven-dimensional M-theory description becomes appropriate. In this regime, the species scale is set by the eleven-dimensional Planck mass. Its explicit dependence on the dilaton can be readily obtained and is given by~\cite{vandeheisteegspecies,becker2006string}
\bea
 \Lambda_s\sim e^{-\frac{\phi}{12}}= (t)^{-\frac{1}{9}}.
\eea
The refined TCC bound~\eqref{refinedTCCbound} is marginally satisfied, as can be seen from
\bea
\left(\frac{t}{t_i}\right)^{\frac{1}{9}}\leq
\left(\frac{t}{t_i}\right)^{\frac{1}{9}}.
\eea

It is worth noting that the eleven-dimensional metric is flat, as expected since no energy sources have been turned on in the eleven-dimensional theory and the refined TCC can be directly checked from the fact that eleven dimensional Hubble parameter is zero. The above cosmological solutions could be extended by including RR and NS--NS sources or by considering other compactifications to lower dimensions. However, we leave these possibilities and focus instead on the implications of the refined TCC bound for the dark dimension scenario.

\section{The normalcy temperature and dark matter desity}
\label{normalcytemperature}
In this section, we investigate how the refined TCC bound~\eqref{refinedTCCbound} affects the normalcy temperature and the dark matter abundance. As is customary in the dark dimension scenario, we assume that dark matter consists of KK gravitons. The cosmological evolution of the universe in the presence of large extra dimensions depends significantly on the production of KK gravitons. The large number of accessible KK modes in the early universe can modify the standard four-dimensional cosmological evolution. This motivates the introduction of the normalcy temperature, which can be understood from different perspectives.

In scenarios with large extra dimensions, the observable universe is localized on a 3-brane, while gravity is the only interaction that can propagate into the higher-dimensional bulk. Therefore, starting, for instance, from the radiation-dominated era, the temperature on the 3-brane can decrease through two distinct mechanisms. As discussed in~\cite{Arkani_Hamed_1999}, the first is the usual cooling mechanism associated with the expansion of the universe:
\bea
\label{standardcooling}
\frac{d\rho}{dt}\sim-3H\rho\sim-3\frac{T^6}{M_{p,4}},
\eea  
The second mechanism is cooling through the leakage of energy into the extra dimension via graviton production. Using the five-dimensional equivalence principle, the energy-momentum tensor localized on the 3-brane couples to the five-dimensional graviton as
\bea
\frac{1}{M^{\frac{3}{2}}_{p,5}}\int d^4x\, h_{\mu\nu}(x^{\mu},z=0)T^{\mu\nu},
\eea
Consequently, the corresponding energy-loss rate is proportional to $M^{-3}_{p,5}$. Then, by dimensional analysis, the evolution of the energy density due to KK-mode production can be estimated as
\bea
\frac{d\rho}{dt}\sim-\frac{T^8}{M^3_{p,5}}.
\eea

Standard four-dimensional cosmological evolution remains a valid approximation when the conventional cooling process, given by~\eqref{standardcooling}, dominates over the energy loss associated with KK-mode production. Therefore, the normalcy temperature is defined as the highest temperature up to which four-dimensional cosmology remains valid. This requirement leads to the bound
\[
T_N\leq\left(\frac{M^3_{p,5}}{M_{p,4}}\right)^{\frac{1}{2}}.
\]

A second motivation for introducing the normalcy temperature arises from the potential overproduction of KK modes. If these modes have sufficiently long lifetimes, as discussed in~\cite{Arkani_Hamed_1999,anchordoqui2}, their accumulated energy density can become large enough to overclose the Universe. Accordingly, the normalcy temperature can also be defined as the highest temperature at which the bulk states remain negligibly populated, ensuring that four-dimensional cosmology provides a good approximation to the cosmological evolution.

This definition was investigated in~\cite{anchordoqui2} under the assumption that the extra dimension stabilizes after reheating to the current micron size of dark dimension. However, in our scenario, the extra dimension continues to evolve rather than stabilizing. We therefore aim to derive an upper bound on the normalcy temperature within the framework of the refined TCC.
 
Since KK gravitons are thermally produced in the early Universe, requiring that their energy density does not exceed the critical density places an upper bound on the reheating temperature. The typical energy of the produced KK gravitons is of order \(E_{\rm KK}\sim T\), while their masses are determined by the KK spectrum, which depends on the radius of the large extra dimension. However, the light KK modes contribute negligibly to the total energy density, whereas the production of heavier modes with \(m_n\gg T\) is exponentially suppressed by the thermal distribution. Consequently, the energy density is dominated by modes with masses \(m_n\sim T\). Since these modes are produced with energies comparable to their masses, they are  non-relativistic at production. Therefore, the KK population can be effectively described as a pressureless fluid at sufficiently late times, with
 \bea
 \label{continuity}
 \dot{\rho}_{KK}+3H\rho_{KK}=\frac{1}{a^3}\frac{\partial}{\partial t}(a^3\rho_{KK})=\Gamma_{KK}\rho_{bath}.
 \eea

The interaction rate, $\Gamma_{KK}$, for the production of a single KK graviton scales as $\sim T^3/M^2_{p,4}$, where the factor $1/M^2_{p,4}$ arises from the universal gravitational coupling, while the factor $T^3$ follows from dimensional analysis. The number of kinematically accessible KK modes at temperature $T$ is determined by the condition $m_n<T$. In the Einstein frame, the KK mass is given by~\eqref{einsteinmass}. Therefore, the total interaction rate, accounting for all accessible KK modes, is given by
\bea
\Gamma_{KK}\sim\frac{T^3}{M^2_{p,4}}\delta n=\frac{T^4}{M^2_{p,4}}R\sqrt{\frac{R}{R_0}}.
\eea

Assuming that KK modes are produced during the radiation-dominated era, we have
\bea
dt=-\sqrt{\frac{90}{\pi^2g_{*}}}\frac{M_{p,4}}{T^3}dT,~~~\rho_{bath}=\frac{\pi^2g_{*}}{30}T^4,
\eea
where $g_{*}$ denotes the effective number of relativistic degrees of freedom contributing to the energy density. Furthermore, entropy conservation during the radiation-dominated era implies that
\bea
\label{entropycons}
a(T)=a(T_t)\left(\frac{g_{*s,t}}{g_{*,s}}\right)^{\frac{1}{3}}\frac{T_t}{T},
\eea
where $g_{*s}$ denotes the effective number of relativistic degrees of freedom contributing to the entropy density. Therefore, the continuity equation~\eqref{continuity} yields the energy density of KK gravitons as follows:
\bea
&&\rho_{KK,t}=\frac{1}{a^3_t}\int_{t_r}^{t_t}dt a^3\Gamma_{KK}\rho_{bath}\\
&&=-\sqrt{\frac{\pi^2g_{*,r}}{10}}\frac{g_{*s,t}}{g_{*s,r}}    \frac{T_t^3}{M_{p,4}\sqrt{R_0}}\int_{T_r}^{T_t}T^2R^{\frac{3}{2}}dT,
\eea
In consideration of~\cite{anchordoqui2}, the large extra dimension is stabilized to $R_0$ after the reheating era. However, in the evolving dark dimension, one need to know the explicit for $R(t)$ to integrate the above integral. Nevertheless, by assuming the refined TCC~\eqref{refinedTCCbound}, we can find an lower bound for the density without specifying the precise time evolution of the extra dimension. Using the entropy conservation relation~\eqref{entropycons}, and by combining\eqref{refinedTCCbound} and \eqref{species-radious}, we have
\bea
R(T)\geq (\frac{g_{*s,r}}{g_{*s}})^2R(T_r)(\frac{T_r}{T})^2,
\eea
therefore, we find the lower bound on the density of KK modes
\bea
\label{darkdensity}
\rho_{KK,t}\geq\sqrt{\frac{\pi^2g_{*,r}}{10}}\frac{g_{*s,t}}{g_{*s,r}}    \frac{(T_tT_r)^3R(T_r)^{\frac{3}{2}}}{M_{p,4}\sqrt{R_0}}log(\frac{T_r}{T_t}).
\eea

We should emphasize that the bound derived above involves both $R_0$ and $R(T_r)$, which are, in principle, independent quantities. Here, $R_0$ denotes a reference radius introduced in Section~\ref{dimensionalreduction} to relate the five- and four-dimensional Planck masses through
\bea
M^2_{p,4}=2\pi R_0M^3_{p,5}.
\eea
 There are two main differences between our estimate~\eqref{darkdensity} and the standard result obtained in~\cite{Gonzalo:2022jac}. The first is the appearance of a logarithmic correction arising from the refined TCC bound. The second concerns the evolution of the extra dimension: in scenarios such as those considered in~\cite{Gonzalo:2022jac,anchordoqui2}, the dark dimension is assumed to stabilize at its present micron scale, at least by the end of the reheating era. Therefore, consistency with the observed dark matter abundance requires a reheating temperature of order $T_r\sim 1\,\mathrm{GeV}$. However, in the evolving dark dimension scenario, since $R(T_r)$ can be much smaller than its present micron-scale value, significantly higher reheating temperatures may be allowed.
 
 To estimate the normalcy temperature, we assume that the dark matter density saturates the bound~\eqref{darkdensity} and neglect all order-one numerical factors. Assuming that the KK modes have sufficiently long lifetimes (see~\cite{anchordoqui2}), the requirement that their energy density does not overclose the Universe implies
\bea
\Omega_{KK,t}=\frac{\rho_{KK,t}}{\rho_{c,t}}<1
\eea
then we have 
\bea
T_r\leq T_N\sim\Big((\frac{R(T_r)}{R_0})^{\frac{1}{2}}\frac{R(T_r)}{\mu m}\Big)^{-\frac{1}{3}}Gev.
\eea
Without specifying the values of $R(T_r)$ and $R_0$, it is not possible to estimate the reheating or normalcy temperature. Nevertheless, let us assume that the refined TCC bound~\eqref{refinedTCCbound} is marginally satisfied. Combining the entropy conservation relation~\eqref{entropycons} with the refined TCC bound, and neglecting all order-one numerical factors, we obtain
\bea
\frac{T_r}{T_t}\sim(\frac{R(T_t)}{R(T_r)})^{\frac{1}{2}},
\eea
we then have 
\bea
T_r\sim (\frac{R(T_r)}{R_0})^{-1}T_t^{-2}Gev^3,
\eea
Here, we have used the fact that $R(T_t)\sim\mu\mathrm{m}$, corresponding to the present length scale of the dark dimension. Assuming that the Hubble expansion rate remains approximately constant during the period of four-dimensional cosmological evolution, the factor $R(T_r)/R_0$ suggests that we can identify $R_0$ with the radius of the extra dimension at the onset of four-dimensional inflation. Imposing the marginal saturation of the refined TCC bound and using the explicit expression for the species scale, we obtain
\bea
\frac{R(T_r)}{R_0}\sim e^{2N}, 
\eea
where $N$ denotes the total number of e-folds during inflation. Therefore, the final result takes the following form:
\bea
\label{reheating-estimation}
T_r\sim e^{-2N}T_t^{-2} Gev^3.
\eea
The present temperature of the Universe is approximately $T_t\sim 3\,\mathrm{K}\sim 10^{-13}\,\mathrm{GeV}$, while the reheating temperature cannot be arbitrarily low without conflicting with observational constraints.

 For a reheating temperature of order $T_r\sim 10^{15}\,\mathrm{GeV}$, which is normally assumed in many inflationary models, the number of e-folds is estimated as follows:
\bea
N\sim 12,
\eea
This value is significantly smaller than the typical estimates of $N\sim 64$ for an inflationary energy scale of order $10^{15}\,\mathrm{GeV}$. In the next section, we use the relation~\eqref{reheating-estimation} to constrain the energy scale of inflationary models.
\section{Energy scale of inflation and the refined TCC}  
\label{inflationbound}

\begin{figure}[H]
	\centering
	\includegraphics[width=0.85\columnwidth]{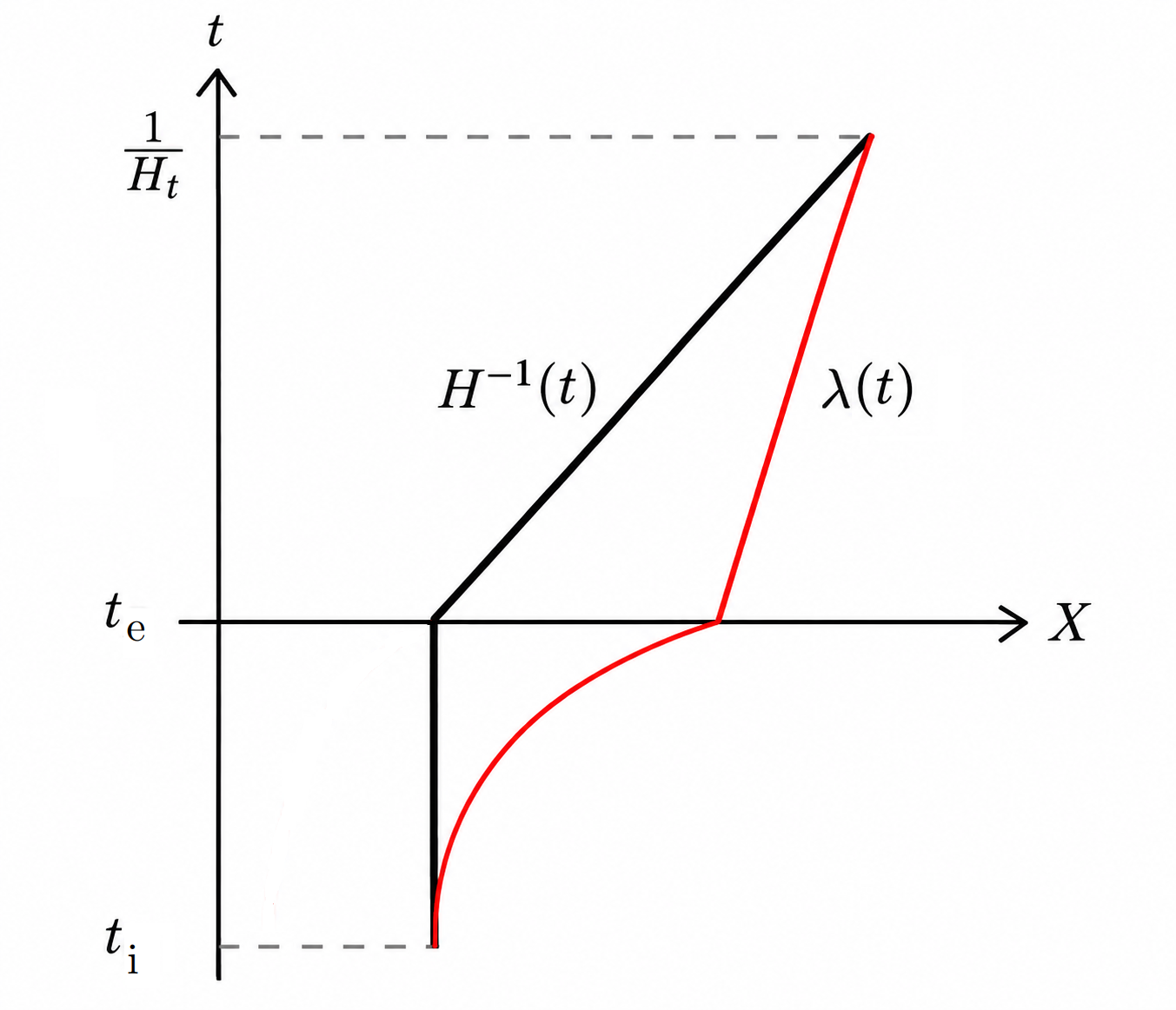}
	
	\caption{Spacetime diagram of inflationary cosmology. The horizontal axis represents physical distance. The times $t_i$ and $t_e$ denote the beginning and end of inflation, respectively, during which the expansion is approximately de Sitter. The red curve represents the physical length of a fixed comoving scale. To solve the horizon problem, the present physical length scale $\lambda(t)$ must have originated from a region lying inside the Hubble horizon at the beginning of inflation.}
	\label{spacetimehis}
\end{figure}

In this section, we use the estimate~\eqref{reheating-estimation} to derive an upper bound on the inflationary energy scale. Inflationary models can resolve the horizon problem provided that the present comoving Hubble radius originated from a region that was inside the Hubble radius at the onset of inflation, as illustrated in Fig.~\ref{spacetimehis}.
This leads to the following bound:
\bea
\label{horizonbound}
\frac{a(t_i)}{a(t)}\frac{1}{H_t}<\frac{1}{H},
\eea
where, as illustrated in Fig.~\ref{spacetimehis}, $a(t)$ and $H_t$ denote the scale factor and Hubble parameter at the present time, respectively, while $H$ is the approximately constant Hubble parameter during inflation. The condition~\eqref{horizonbound} can be rewritten as
\bea
\frac{1}{H}e^{N}\frac{a_R}{a_e}\frac{T_r}{T_t}\left(\frac{g_{*s,r}}{g_{*s,t}}\right)^{\frac{1}{3}}\sim\frac{1}{H_t}.
\eea
We assume instantaneous reheating, so that $a_R\sim a_e$. Furthermore, to obtain an order-of-magnitude estimate of the inflationary energy scale, we neglect all order-one numerical factors. Under the assumption of instantaneous reheating, the reheating temperature is related to the inflationary potential as $T_r\sim V^{\frac{1}{4}}$.

However, there is a subtlety here. Before the normalcy temperature which we roughly take it to be the same as the reheating temperature, the cosmology is essentially higher dimensional and effective four dimensional approximation breakdown. Therefore, one may expect a highly complicated brane world cosmology~\cite{Langlois_2002,papantonopoulos2002branecosmology} originated from string theory to explore this stage of universe. However under the assumption that the Hubble parameter $H$ during inflation is controlled by the energy potential of inflaton~ $H\sim V^{\frac{1}{2}}/M_{p,4}$ which is standard in inflationary models, we can estimate the energy scale of inflationay models which are consistent with the refined TCC.  The present Hubble parameter is of order $H_t\sim 10^{-43}\,\mathrm{GeV}$ and finally, using Eq.~\eqref{reheating-estimation} to express the reheating temperature in terms of the number of e-folds, we obtain
\bea
V^{1/4}\sim (10^{-16}-10^{-17})M_{p,4},
\eea

It is a more restrictive bound on energy scale of inflationary models than the standard refined TCC~\cite{Bedroya:2019tba} with the same assumptions. We have also used the marginally satisfied version of the refined TCC and we may see the above estimation as an upper bound. We expect such a low bound on the energy scale of inflation put also a very significant bound on the power spectrum of gravitational waves. 
\section{Conclusion}
In this paper, we have investigated the implications of the refined TCC~\eqref{refinedTCCbound} in the presence of large extra dimensions within the dark dimension scenario. We first presented evidence supporting the refined TCC bound from string theory and M-theory. We then argued that the refined TCC favors an evolving dark dimension, a scenario that is also more consistent with the DESI data. By applying the refined TCC bound, we derived an upper bound on the dark matter density. Finally, we obtained an upper bound on the inflationary energy scale consistent with the refined TCC, finding
\[
V^{\frac{1}{4}}\sim (10^{-16}-10^{-17})M_{p,4}.
\]

These predictions are totally model independent and we have only used the consequences of the refined TCC and the requirement of inflationary models that the current Hubble scale perturbations should originates inside the Hubble Horizon during inflation. 
	\bibliographystyle{apsrev4-1}
	\bibliography{mybib}  
\end{document}